\documentclass[aip,reprint]{revtex4-1}
\usepackage{mhchem}
\usepackage{graphicx}
\usepackage{booktabs}
\usepackage{amsmath}
\usepackage{tabularx}
\usepackage{array}
\usepackage[hidelinks]{hyperref}
\draft 

\begin{document}

\title{A True Arbitrary Waveform Programmable Pulsed NMR and NQR Setup for Undergraduate Instruction} 



\author{Dante Ratchev}
\affiliation{Department of Physics, University of Illinois at Urbana-Champaign, 1101 W Springfield Avenue, Urbana, 61801-3080, IL, USA}
\author{Shivjeet Chanan}
\affiliation{Department of Physics, University of Illinois at Urbana-Champaign, 1101 W Springfield Avenue, Urbana, 61801-3080, IL, USA}
\author{Eugene V. Colla}
\affiliation{Department of Physics, University of Illinois at Urbana-Champaign, 1101 W Springfield Avenue, Urbana, 61801-3080, IL, USA}

\author{Russell W. Giannetta}
\email{russg@illinois.edu}
\affiliation{Department of Physics, University of Illinois at Urbana-Champaign, 1101 W Springfield Avenue, Urbana, 61801-3080, IL, USA}


\date{\today}

\begin{abstract}
Nuclear magnetic resonance (NMR) and nuclear quadrupole resonance (NQR) spectroscopy provide valuable opportunities for undergraduate students to experimentally investigate nuclear spin dynamics and quantum mechanics. However, commercial benchtop spectrometers commonly used in undergraduate laboratories can limit access to the underlying electronics and flexibility in RF waveform control. Here, we present a modular pulsed-NMR/NQR spectrometer for undergraduate instruction built with a commercially available arbitrary waveform generator and custom software developed in the Keysight Visual Engineering Environment. The spectrometer supports common experimental protocols as well as arbitrary pulse sequences, programmable pulse envelopes, and phase cycling. Its modular design provides direct access to individual hardware components, facilitating student investigation, testing, and troubleshooting. We demonstrate the system's capabilities through NMR measurements of glycerin and NQR measurements of \ce{NaClO3}, and outline representative experiments for student exploration. The setup provides a hands-on platform for students to develop and understanding of NMR/NQR instrumentation and magnetic-resonance principles through guided experiments and opportunities for individual exploration and research.
\end{abstract}

\pacs{}

\maketitle 

\section{Introduction}
Nuclear magnetic resonance (NMR) and nuclear quadrupole resonance (NQR) spectroscopy are widely used experimental techniques, with applications spanning from biology to condensed matter physics. NMR exploits the interaction between nuclear magnetic moments and an applied magnetic field, while NQR probes nuclei with electric quadrupole moments through their interaction with local electric-field gradients.\cite{Slichter1990} These complementary techniques enable the investigation of a wide range of physical and chemical systems, including the chemical structure of organic molecules,\cite{Corey1955} gradient-field based applications to magnetic resonance imaging (MRI),\cite{Damadian1971} the characterization of superconducting states,\cite{HebelSlichter1959} nuclear spin systems relevant to quantum information processing,\cite{Chuang2005} the identification of pharmaceutical polymorphs,\cite{Trontelj2020} and the detection of explosives and illicit drugs.\cite{Osan2007}

Undergraduate experiments in magnetic resonance can introduce students to fundamental concepts in quantum mechanics and spin dynamics, as well as practical skills in RF pulse calibration, Fourier analysis, and the interpretation of experimental signals. Experiments such as free-induction-decay measurements, inversion recovery, spin echoes, and Carr-Purcell-Meiboom-Gill (CPMG) sequences allow students to explore fundamental processes such as spin precession, relaxation, and dephasing. This exploration helps students understand how interactions between nuclear magnetic moments and applied magnetic fields, as well as nuclear quadrupole moments and local electric-field gradients, can be used to probe the local magnetic, electronic, and structural environments surrounding atomic nuclei.

However, the educational value of a magnetic resonance spectrometer extends beyond the measurements it can perform. Opportunities to examine and modify the individual components of the signal chain can help students develop a deeper understanding of how signals are generated, transmitted, detected, and processed, while providing practical experience in RF engineering and electronics. Additionally, a spectrometer that supports the generation of custom waveforms and pulse sequences beyond conventional protocols allows students to apply concepts learned from established magnetic resonance experiments to design and test their own sequences. Through this process, students gain deeper insight into why particular pulse sequences are suited to specific measurements. Together, these experiences equip students with the hands-on technical and problem-solving skills needed to design, operate, and troubleshoot experimental systems in both research and engineering settings.

Most experimental laboratory courses that teach pulsed NMR/NQR spectroscopy use bench-top spectrometer setups which control both the RF output transmission and RF input signal processing (e.g., the Bruker Fourier 80, Magritek Spinsolve, and Nanalysis 60Teach ).\cite{BrukerFourier80, MagritekSpinsolve, Nanalysis60Teach} While these systems provide reliable platforms for undergraduate experiments, their integrated designs can limit access to individual signal-chain components. Additionally, repairs requiring specialized servicing or replacement parts can result in substantial costs and extended downtime. More modular conventional teaching systems, such as the TeachSpin PS2-C, specifically address this limitation by providing access to the underlying electronics, but remain focused on a narrower range of NMR experiments and offer less flexibility in RF pulse programming.\cite{TeachSpinPS2C}

Several approaches have been developed to address the limitations of conventional magnetic-resonance instrumentation and further their capabilities. One approach uses field-programmable gate arrays (FPGAs) to implement programmable pulse-sequence control and RF generation, often incorporating direct digital synthesis (DDS) to generate the RF waveforms.\cite{Schwilch2002, Webber2018, Lesot2019} These systems provide considerable flexibility in pulse programming and hardware configuration, although their development and modification may require familiarity with digital hardware design. 

An alternative approach is to use commercially available arbitrary waveform generators (AWGs) for RF pulse generation. AWGs generate waveforms from digitally stored samples, allowing the pulse amplitude, phase, and envelope to be specified directly through software. This provides flexibility in the design of RF excitation waveforms without requiring the development of a custom FPGA-based pulse-generation system.

Open-source approaches have also sought to improve the accessibility and adaptability of magnetic-resonance instrumentation through user-modifiable hardware and software, including systems based on multifunction I/O devices and microcontrollers.\cite{Bryden2021,Tayler2024} These systems offer relatively low-cost alternatives to conventional magnetic-resonance instrumentation, although their demonstrated implementations primarily target low-field or sub-MHz operation. While both systems support programmable pulse sequences and pulse-phase control, neither demonstrates the high-speed, sample-defined RF pulse control available with an AWG-based approach.

Here, we present a modular, easy-to-assemble, pulsed-NMR/NQR spectrometer designed for undergraduate instruction that combines accessible commercial instrumentation with independently accessible electronic components. The spectrometer consists of a commercially available Keysight 33521B true arbitrary waveform generator for RF pulse generation and a separate waveform generator for receiver mixing, avoiding the need to develop a custom FPGA-based pulse-generation architecture. The system is controlled by custom software developed in the Keysight Visual Engineering Environment (VEE), which is available alongside the spectrometer design. The modular architecture provides students with direct access to the signal-generation and receiver electronics. It also offers built-in options for common pulse sequences and experiments alongside the flexibility to implement custom sequences, pulse envelopes, and phase-cycling schemes for further exploration.

To demonstrate the system's suitability for undergraduate instruction, we present representative NQR measurements of sodium chlorate ($\ce{NaClO3}$) and NMR experiments using glycerin, with accompanying experimental procedures and guidance for further investigation. These experiments provide a foundation for using our spectrometer design to investigate the signal chain and explore fundamental concepts in magnetic resonance. Topics include the free induction decay, pulse calibration, longitudinal and transverse relaxation, spin echoes, CPMG sequences, and diffusion. 

\begin{table*}[t]
    \centering
    \caption{Key components of the experimental apparatus.}
    \label{tab:components}
    \begin{tabularx}{\textwidth}{l l l X}
        \hline\hline
        Component & Manufacturer & Model & Relevant specification \\
        \hline
        Arbitrary waveform generator (master) & Keysight & 33521B & 250 MSa/s sampling rate, 30MHz range, $<40$ ps jitter\\
        Two-channel waveform generator (mixing) & Keysight & 33520B & 250 MSa/s sampling rate, 30 MHz range, $<40$ ps jitter \\
        RF amplifier & ENI & ENI 320L & 50 dB gain, $0.25-110$ MHz range, 1 V$_\mathrm{pp}$ max input \\
        Data acquisition unit & Keysight & U2353A$^{a}$ & 500 kSa/s total sampling rate \\
        \hline\hline
    \end{tabularx}
    
    \vspace{2pt}
    \begin{flushleft}
        \footnotesize
        $^{a}$ The U2353A is discontinued but remains available through secondary markets. A current alternative is the Keysight DAQ970A with the DAQM909A digitizer module. However, the provided control code is specific to the U2353A and requires modification for the newer system. See the repository referenced in the Supplementary Material.
    \end{flushleft}
\end{table*}
\begin{figure*}
\centering
\begin{minipage}{0.60\textwidth}
\raggedright
    \textbf{a)}
    \includegraphics[width = \linewidth]{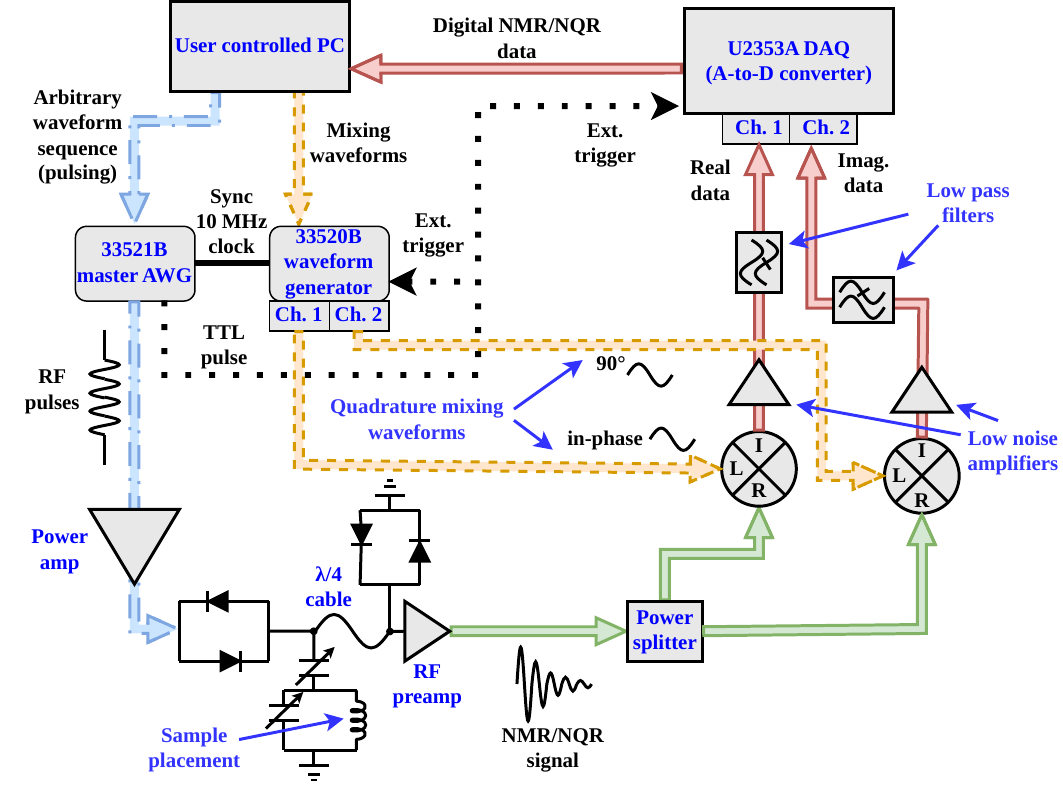}
\end{minipage}
\hfill
\begin{minipage}{0.39\textwidth}
    \raggedright
    \textbf{b)}
    \includegraphics[width=\linewidth]{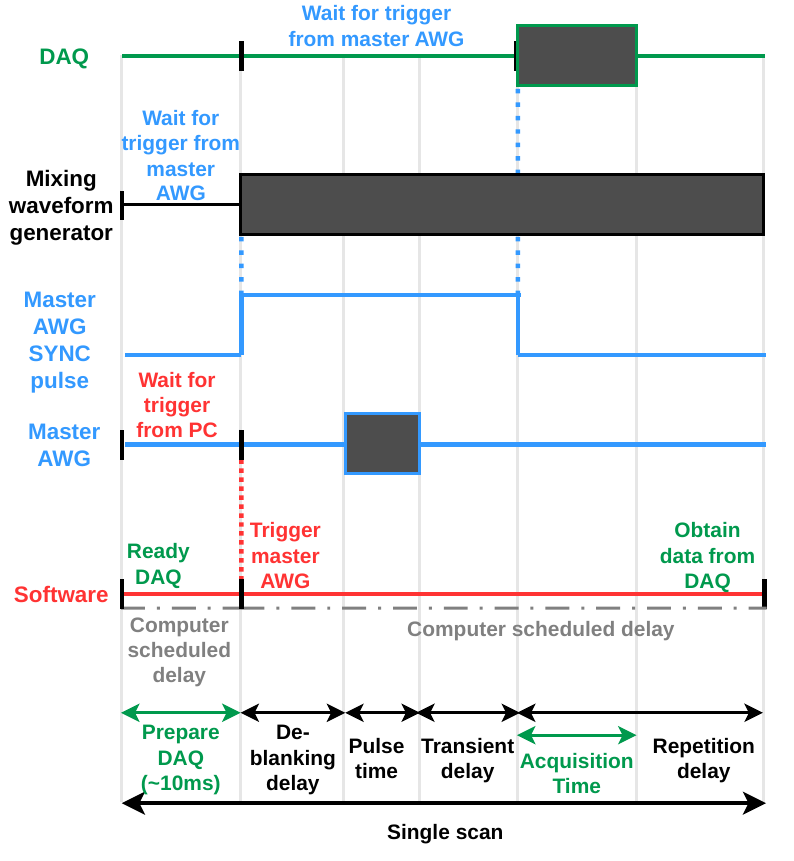}
  \end{minipage}
\caption{(a) Schematic of the spectrometer setup. A Keysight 33521B arbitrary waveform generator (AWG), controlled by a personal computer (PC), generates the radio frequency (RF) pulses. The dash-dotted lines trace the pulse path through an amplifier and crossed diode pair to the probe circuit. After passing through the quarter-wave cable, the resulting nuclear magnetic resonance (NMR) / nuclear quadrupole resonance (NQR) signal enters quadrature mixers, where it is mixed with local oscillator signals (dashed lines) at the RF carrier frequency provided by a Keysight 33520B waveform generator. The resulting signal is processed by low noise amplifiers and filters and subsequently digitized and sent to the PC.(b) Timing diagram for a single scan using a general pulse sequence. Each scan, the PC software prepares the data acquisition (DAQ) unit to digitize data and triggers the 33521B master AWG. Following the delay and pulse timings shown, the Master AWG triggers the 33520B to output the local oscillator waveforms, outputs the RF pulse sequence, and triggers the DAQ unit to begin digitization. The software then retrieves the acquired data from the DAQ unit and proceeds to the next scan. The delay and pulse durations depicted are not to scale.
}
\label{fig:schematic_diagram}
\end{figure*}
\section{Experimental Setup and Capabilities}
\subsection{System Architecture}

A block diagram of the spectrometer architecture is presented in Fig.~\ref{fig:schematic_diagram} (left), and the major components are summarized in Table~\ref{tab:components}. A detailed breakdown of the costs of spectrometer components is also provided in the Supplementary Material. A Keysight 33521B arbitrary waveform generator (AWG), referred to as the master AWG, serves as the experimental setup's central timing unit and generates the pulse sequences sent to the sample. Its internal 10 MHz reference oscillator provides the master timing reference, while an internal phase-locked loop (PLL) generates a 250 MHz clock for waveform generation. The 33521B provides high-fidelity signal generation up to 30 MHz by combining a 250 MSa/s sampling rate, 16-bit amplitude resolution, less than $40$ ps jitter, and less than $ 0.04\%$ total harmonic distortion 
(THD).\cite{KeysightTrueform2026,KeysightDataSheet} Furthermore, its Trueform waveform-generation architecture employs real-time digital interpolation and filtering to reproduce arbitrary waveform samples without the sample-skipping artifacts associated with conventional DDS architectures.\cite{KeysightDDSvsTrueform} These capabilities support a range of low-field NMR/NQR applications without external frequency translation.

The RF pulses are amplified by an ENI 320L RF power amplifier and routed through a crossed-diode pair to the NMR/NQR probe circuit. A quarter-wave cable connects the probe junction to the RF preamplifier, with a second crossed-diode pair at the preamplifier input to protect the receiver chain. Together, the quarter-wave cable and diode pairs form a current-biased transmit/receive switch. During transmission, the receiver branch appears as an open circuit while the probe branch provides a path for the RF pulses. During reception, the transmission branch is isolated while the NMR/NQR signal is directed toward the receiver. The signal is then amplified and passed to a power splitter, which directs it into the RF input ports of two Mini-Circuits double-balanced mixers.

The local oscillator signal is provided by a Keysight 33520B two-channel waveform generator, which shares the same mentioned specifications of the master AWG but does not support arbitrary waveform generation. The 33520B, referred to as the mixing waveform generator, generates sinusoidal bursts at the carrier frequency. Channel 1 outputs the in-phase signal ($0^\circ$ phase shift) relative to the master AWG, while channel 2 outputs the quadrature signal ($90^\circ$ phase shift). These signals are sent to separate mixers.

The master AWG coordinates the timing of each spectrometer scan through its programmable waveform sequence and TTL synchronization output. The rising edge of the TTL output triggers the mixing waveform generator, while its falling edge triggers signal acquisition by the data acquisition (DAQ) system. The timing diagram in Fig.~\ref{fig:schematic_diagram} (right) illustrates the sequence of operations during a single scan. The AWG-controlled sequence also maintains a reproducible phase relationship of the transmitted RF signal between scans, which is important for phase-sensitive measurements and coherent averaging. Further details on how the Keysight 33521B's arbitrary waveform sequencing capabilities are used to generate the precise timing and pulsing behavior are provided in the Supplementary Material.

After mixing, the down-converted signals are amplified by homemade low-noise amplifiers, filtered, and digitized by a Keysight U2353A data acquisition device. The U2353A provides a total sampling rate of 500 kSa/s, corresponding to 250 kSa/s per channel in our two-channel configuration. The digitized signals are then sent to the control computer and processed using custom software developed in Keysight VEE. This process is repeated for each spectrometer scan, with the software averaging and displaying the acquired data.

The modular architecture allows individual components to be replaced or adapted to suit different experimental objectives and samples. For example, the probe and corresponding quarter-wave cable can be exchanged to accommodate different NMR/NQR measurements without modifying the rest of the system. This modularity also facilitates troubleshooting by allowing individual components and signal paths to be tested independently. 

The open design provides direct access to the individual components of the entire spectrometer, including both the transmission and receiver chains. An oscilloscope can be used at multiple points throughout the system to visualize the RF pulses and NMR/NQR signals at different points in the signal chain. For oscilloscope measurements, an attenuator is required following the power amplifier, and the signal should not be probed directly after the sample but only after the diode. This accessibility allows students to directly observe the function of individual components and their contributions to the generation and detection of NMR/NQR signals, and provides a hands-on alternative to the traditional black-box approach to NMR/NQR instrumentation. This system has been implemented in the Modern Experimental Physics (PHYS 403) course at the University of Illinois Urbana-Champaign, where students have used the apparatus to gain hands-on experience with NMR/NQR instrumentation and signal acquisition.

Additional details regarding instrument communication with the personal computer, software configuration, and the setup of the VEE control environment are provided in the Supplementary Material.

\subsection{Experimental Capabilities \label{capabilities}}
The modular design of the spectrometer and the use of an arbitrary waveform generator enables a range of applications for both instructional and research use. This section outlines the system's experimental capabilities in detail, while Section~\ref{examplexperiments} presents selected experiments that we consider particularly useful as starting points for student exploration of key physical concepts.

The spectrometer supports conventional single and double pulse experiments. Both experiments offer control over the pulse frequency, amplitude, duration, phase, carrier waveform, and pulse envelope, as well as the timing and acquisition parameters. The single-pulse experiment provides a starting point for exploring excitation conditions, while the double-pulse experiment allows students to study the dependence of the spin response on the interval between two pulses and their respective pulse lengths. These experiments include spin-echo and inversion-recovery measurements. The pulse envelopes can be selected from predefined shapes, including rectangular, Gaussian, sinc, and Hermite, or specified arbitrarily.

\begin{figure}
\centering
\includegraphics[width = \linewidth]{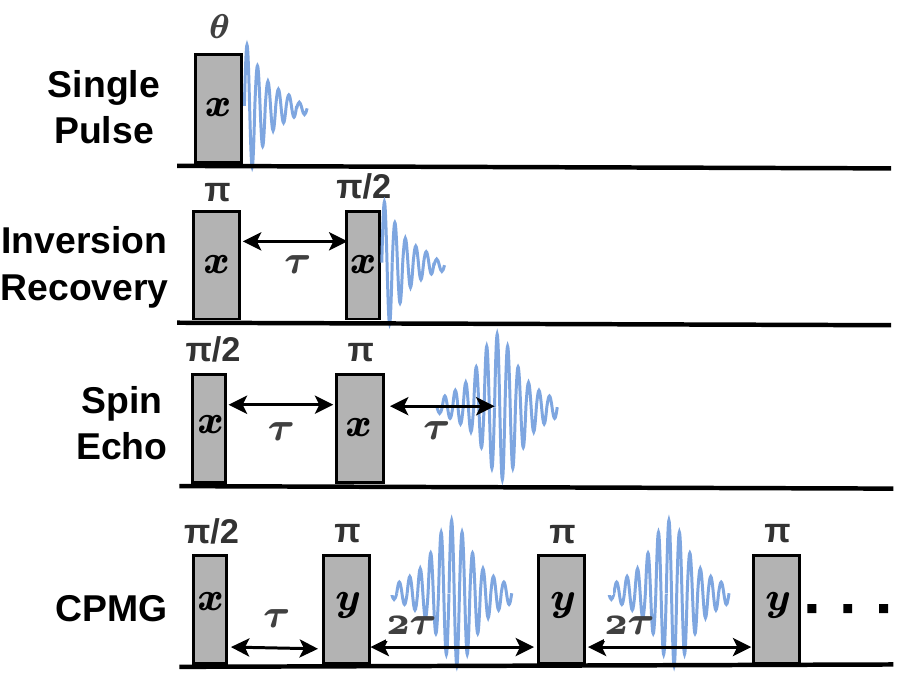}
\caption{Depiction of single pulse, inversion recovery, spin echo, and Carr-Purcell-Meiboom-Gill (CPMG) pulse sequences and their corresponding expected signal responses. The parameter $\tau$ denotes the time interval between pulses, the angle above each pulse indicates its flip angle, and the $x$ or $y$ denote each pulse's phase.
}
\label{fig:pulse_sequences}
\end{figure}

The available pulse sequences also include the Carr-Purcell-Meiboom-Gill (CPMG) sequence, in which a train of refocusing pulses is applied to generate multiple spin echoes.\cite{CarrPurcell1954, MeiboomGill1958} The CPMG sequence and the expected spin echo train is depicted along with other discussed pulse sequences in Fig.~\ref{fig:pulse_sequences}. The excitation and refocusing pulse durations, inter-pulse spacing, and number of echoes can all be adjusted, with up to 40 echoes available in a single acquisition. This sequence allows students to investigate transverse relaxation and the influence of pulse timing on the observed echo train. 

The system also provides automated nutation-curve measurements, which characterize the dependence of the measured signal on RF pulse duration. This allows students to obtain a nutation curve directly, rather than performing and processing a series of single-pulse experiments individually. The program varies the pulse duration over a user-defined range and step size, acquires the corresponding signal at each duration, and extracts the area under its Fourier transform using either a Lorentzian fit or trapezoidal integration.

Several phase-cycling schemes are available to suppress unwanted signal contributions and acquisition artifacts. Using some form of phase-cycling is strongly recommend for routine measurements, as it suppresses DC offsets, quadrature errors, and gain imbalances between the real and imaginary signal channels. The single-pulse, double-pulse, nutation curve and CPMG programs support the classic four-step CYCLOPS cycle,\cite{HoultRichards1975} while the double-pulse program additionally provides phase cycles suited to spin-echo and inversion-recovery experiments as outlined by Kingsley.\cite{Kingsley1994} These options allow students to compare measurements with and without phase cycling and explore how pulse and receiver phase choices affect the acquired signal.

Beyond the predefined programs, the arbitrary waveform generator allows users to construct custom pulse envelopes, phase cycles, and pulse sequences, subject to the available AWG memory. This flexibility supports student-designed experiments and more specialized applications, including research in RF pulse-sequence engineering.

\subsection{Software and User Interface}
Custom software developed in the Keysight Visual Engineering Environment (VEE) provides a graphical user interface (GUI) through which students configure experiments, control the spectrometer, acquire data, and analyze the resulting NMR/NQR signals. The software configures the instruments, generates and transfers the arbitrary waveform sequence to the master AWG, and controls each scan. It also averages, visualizes, and Fourier transforms the acquired data, which can be exported along with the corresponding experimental parameters for further analysis. Images of the graphical interface and additional details regarding its implementation are included in the Supplementary Material.

For Fourier-transformed data, the real and imaginary components of the spectrum can be viewed, as well as its magnitude. Although the mixing waveform generator is phase-locked to the excitation pulse, the detected signal exhibits an arbitrary phase offset relative to the reference local oscillator due to instrumental propagation delays and spin precession during the receiver transient delay. An optional phase-correction step is therefore provided to align the real component of the spectrum with the absorptive line shape.

The software provides manual and automatic phase correction options. The automatic correction, based on the method of de Brouwer,\cite{deBrouwer2009} optimizes a zero-order phase correction, $\phi_0$, and, optionally, a first-order phase correction, $\phi_1$, which accounts for phase variation with frequency. For spectra containing a single narrow peak, a zero-order correction alone is recommended, as the optimization may otherwise converge to an artificially large $\phi_1$. For spectra spanning multiple peaks, both corrections can be used. These options allow for an exploration of the relationship between the absorptive and dispersive spectral components and the role of phase in their relative contributions to the spectrum.

\section{Representative Experiments \label{examplexperiments}}
\subsection{Experimental Samples and Probe Configurations}
The following experiments demonstrate the spectrometer's capabilities using representative NMR and NQR samples. The particular magnet, probes, and samples described here are used for these measurements but are not requirements of the spectrometer design.

The NMR measurements are performed in an electromagnet with 4-in. diameter pole faces and a 2-in. gap. The maximum generator frequency of 30 MHz sets the upper limit of the magnetic field for proton NMR. The field profile is relatively inhomogeneous, approximately 600 ppm over a 1 cm$^3$ volume, so small samples (0.1--0.2 cm$^3$) are used to avoid distorted line shapes. To date, liquids including glycerin and water with varying amounts of $\ce{CuSO4}$ have been used for student measurements. The probe is designed for easy insertion of different samples contained in sections of 3 mm glass NMR tubes.

Both the NMR and NQR probes are of conventional design. Each uses a pair of manually tunable high-voltage capacitors for tuning and matching the probe to the 50-$\Omega$ coaxial input/output line. Students use a network analyzer to adjust the capacitors for minimal reflection at the frequency of interest. An understanding of both complex impedance and basic transmission-line theory supplements the knowledge acquired in other coursework.

NQR provides an opportunity for students to move beyond familiar spin-$1/2$ systems and apply concepts from classical electricity and magnetism, including nuclear quadrupole moments and electric-field gradients, to higher-spin dynamics. It also illustrates a concrete application of the electric-field gradient, an otherwise somewhat abstract concept. Unlike NMR, NQR is observable in zero magnetic field, eliminating the need for an electromagnet and its associated stable, high-current power supply.

For the representative NQR measurements, we focus on a well-studied example: NQR of the $^{35}$Cl nucleus in $\ce{NaClO3}$, a spin-$3/2$ system in a symmetric electric-field gradient that was first studied over 70 years ago. \cite{Bloom1955} The mathematics of NQR can quickly become complicated, but this system is treated in Abragam's classic text at a level accessible to undergraduates. \cite{Abragam1961} Our measurements are performed using student-grown single crystals with total volumes of 0.1--0.2 cm$^3$. The $^{35}$Cl line at 29.94 MHz has a relatively short $T_1$ of 46 ms, permitting extensive signal averaging within limited laboratory periods. A modest field (less than 20 G) from a simple solenoid generates multiple, easily observable sidebands. The $^{37}$Cl line near 25 MHz, despite its lower natural abundance, can also be observed with a modest change in the probe component parameters. The same electronics are used for both NMR and NQR, but the convenience of illustrating nuclear resonance without a magnet cannot be overemphasized.
\subsection{Exploring the Signal Chain}
\begin{figure}
\centering
\includegraphics[width = \linewidth]{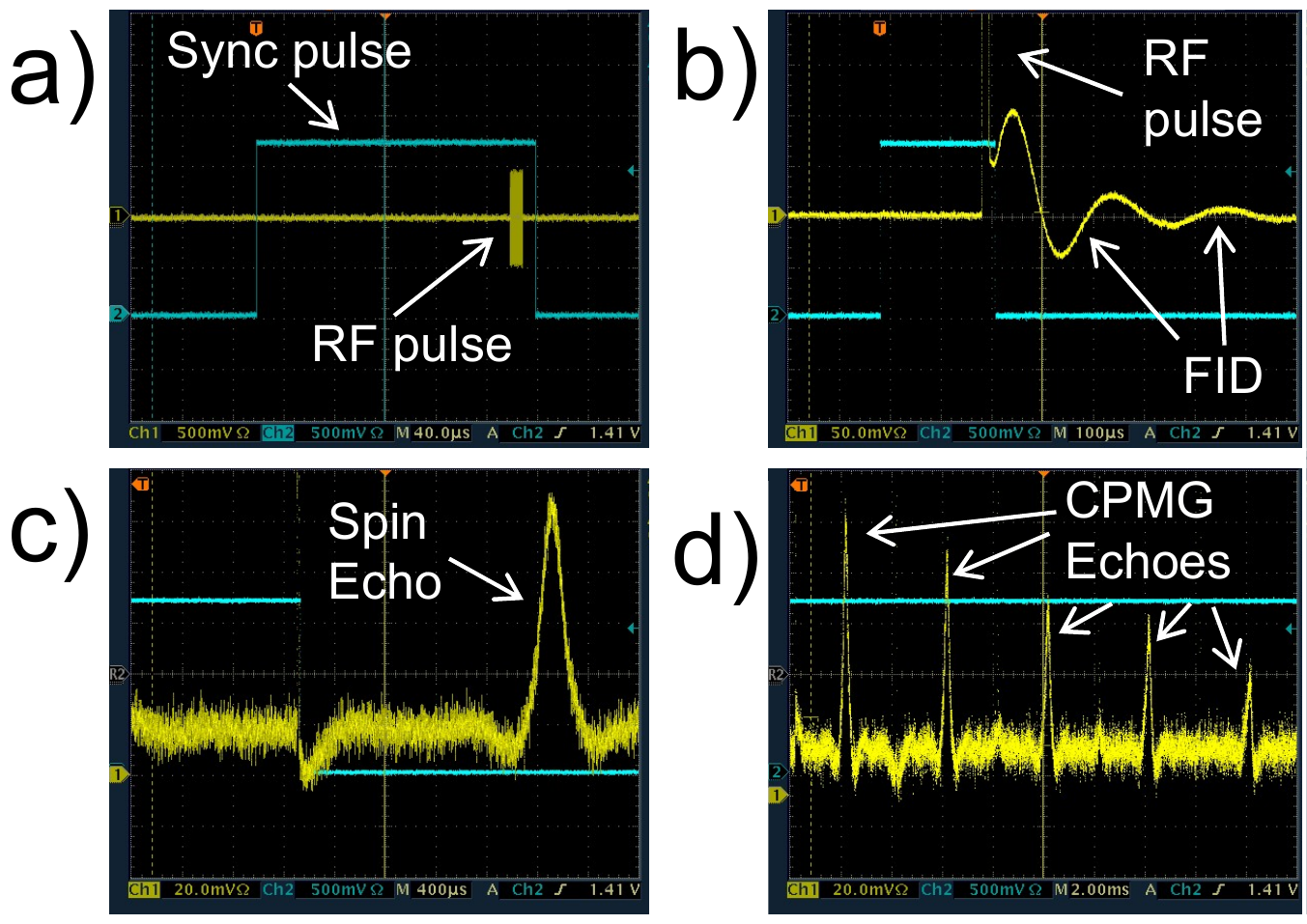}
\caption{Oscilloscope traces illustrating signals observed at different points in the spectrometer. (a) Master AWG sync pulse and a $10\ \mu$s RF pulse, measured at the master AWG output. (b) Sync pulse, RF pulse, and resulting free induction decay (FID), measured immediately before the DAQ unit. (c) Spin echo signal and (d) Carr-Purcell-Meiboom-Gill (CPMG) echo train, also measured immediately before the DAQ unit. The NMR signals in (b)-(d) were acquired from a glycerin solution in a $0.7$ T magnetic field.}
\label{fig:scope_traces}
\end{figure}
The modular spectrometer design enables investigation of the signal chain using an oscilloscope, with the master AWG's sync output providing a trigger synchronized to the pulse sequence. Depending on the measurement point, the RF pulses can be observed before and after amplification, the mixing waveforms can be examined, and the effects of individual reciever components on the NMR/NQR signal can be investigated, including those of the preamplifier, mixers, low-noise amplifiers, and low-pass filters. Measurements can be made at various points along the signal chain, as long as the measurement is before the power amplifier or after the diode following the quarter-wave cable. The signal can also be monitored directly after the power amplifier as long as the suitable attenuation is used to protect the oscilloscope input. 

Because NMR/NQR signals may be too weak to distinguish from noise in a single acquisition, oscilloscope observations of the magnetic resonance signal are most useful when the signal amplitude is sufficiently large. Figure~\ref{fig:scope_traces} shows oscilloscope traces obtained using this procedure for a signal well above the noise floor. The traces include a $10\ \mu$s RF pulse measured at the master AWG output and, for NMR measurements of a glycerin solution in a $0.7$ T magnetic field, a free induction decay (FID), spin echo, and CPMG echo train, all measured immediately before the DAQ unit.
\begin{figure}
\centering
\includegraphics[width = \linewidth]{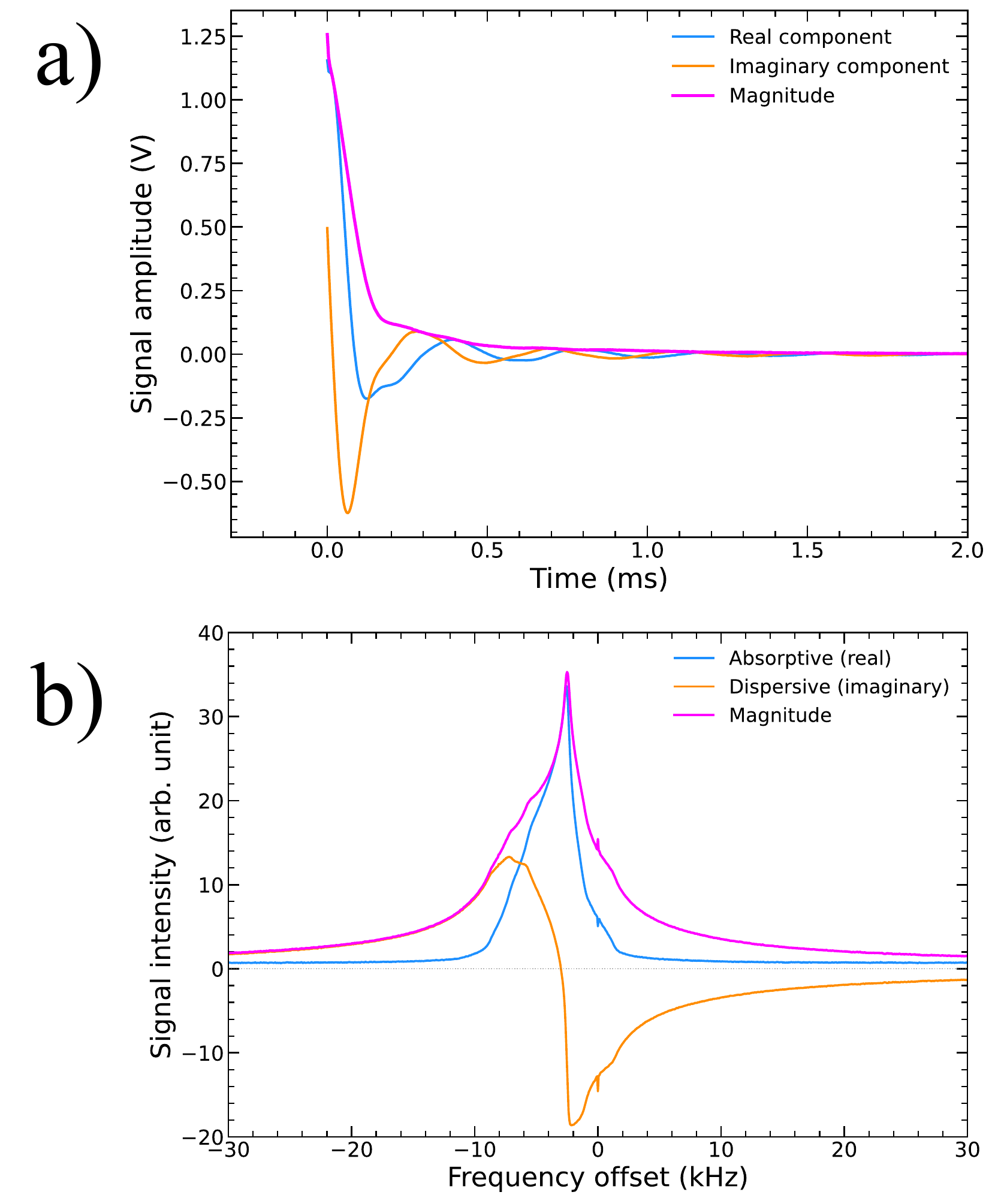}
\caption{NMR free induction decay (FID) and corresponding Fourier transform measured from glycerin in a static magnetic field of 0.7 T. (a) Time-domain FID showing the amplitude, real, and imaginary signal components. (b) Frequency-domain spectrum showing the real (absorptive), imaginary (dispersive), and magnitude components as functions of frequency offset from the RF pulse carrier frequency.}
\label{fig:singlefid}
\end{figure}

Oscilloscope measurements can also help students develop an intuitive understanding of phase cycling. By observing the signal while a phase cycle is enabled, particularly at any point in the receiver chain after the mixers, students can investigate how the phases of the acquired signals vary between steps of the cycle and how their combination during post-processing retains desired signal contributions while suppressing unwanted ones. These exercises develop practical experience interpreting electrical signals and tracing their behavior through an electronic system, skills that are useful when troubleshooting or developing other experimental setups.

\subsection{Free Induction Decay and Pulse Calibration}

The single pulse experiment provides a starting point for observing the free induction decay (FID) and investigating how the excitation and acquisition parameters affect the measured signal. Figure~\ref{fig:singlefid} shows a representative FID measured from glycerin in a static magnetic field of 0.7 T. Panel (a) shows the time-domain signal, including its amplitude, real, and imaginary components, while panel (b) shows the corresponding Fourier transform, including the real (absorptive), imaginary (dispersive), and magnitude components as functions of frequency offset from the RF pulse carrier frequency.

Students should begin with a rectangular pulse envelope and enable the four-step CYCLOPS phase cycle for routine measurements, unless investigating phase cycling itself. The number of repetitions can initially be set to 100 and adjusted based on the sufficiency of the signal-to-noise ratio of the data acquired.

The pulse carrier frequency should be selected near the expected resonance frequency, and the acquired spectrum can be used to locate the NMR/NQR signal more precisely. The transient delay should be adjusted to allow the receiver ring-down to decay before digitization begins; the appropriate value depends on the probe coil. The repetition delay should also be chosen with care, since incomplete longitudinal relaxation between scans can affect the measured signal amplitude. Students can initially use a conservative delay based on an estimate of $T_1$ and, after measuring $T_1$, use a delay of approximately $5T_1$ when near-complete recovery is desired.

Once a clear FID has been obtained, the RF pulse duration can be varied while keeping the other parameters fixed, and the resulting changes in signal amplitude can be observed. This provides a qualitative introduction to pulse calibration and allows the durations corresponding to $90^\circ$ and $180^\circ$ rotations of the spin magnetization to be estimated. These estimates can subsequently be refined using the automated nutation-curve measurement described in the following subsection. 

\subsection{Nutation Curve}
\begin{figure}
\centering
\includegraphics[width = \linewidth]{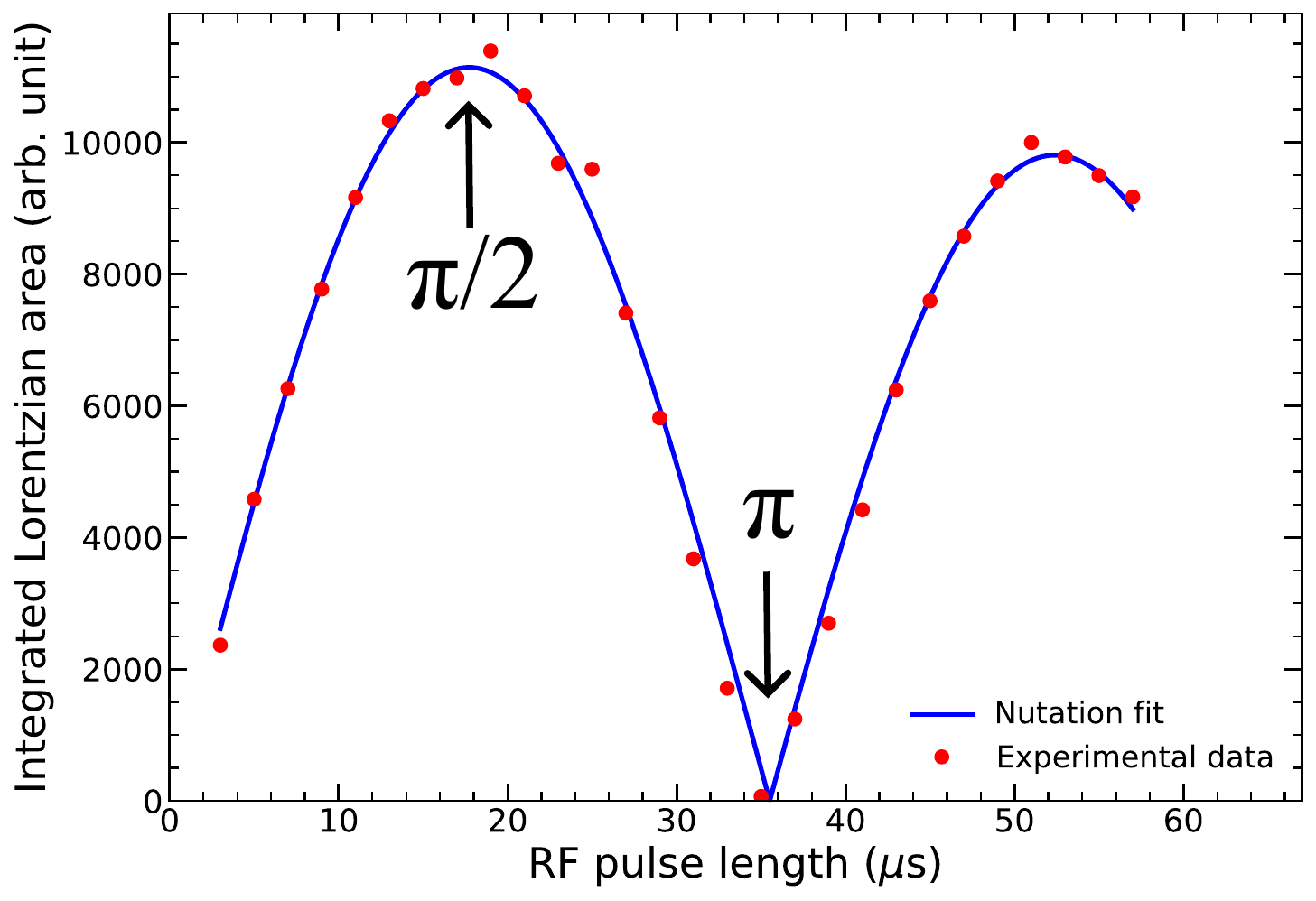}
\caption{Representative nutation curve measured using NQR in a sodium chlorate ($\ce{NaClO3}$) sample. The integrated area of a Lorentzian fit to the spectral peak is plotted as a function of RF pulse duration, together with a fit to an absolute-sine function with a Gaussian decay envelope. The fitted curve is used to estimate the pulse durations corresponding to $90^\circ$ and $180^\circ$ rotations of the spin magnetization.}
\label{fig:nutation_nqr}
\end{figure}
The nutation-curve interface automates the measurement of signal amplitude as a function of RF pulse duration, allowing students to estimate the pulse lengths corresponding to $90^\circ$ and $180^\circ$ spin rotations for use in multi-pulse sequences. At each pulse duration, the signal is quantified either by integrating a Lorentzian fit to the spectral peak or by numerical integration using the trapezoidal rule. Lorentzian fitting is recommended, although numerical integration may be preferable for strongly non-Lorentzian spectra. Figure~\ref{fig:nutation_nqr} shows a representative NQR nutation curve measured in sodium chlorate, together with a fit to the data.

For an ideal, uniformly excited spin sample, the signal magnitude follows an absolute-sine dependence on pulse duration. This dependence can be fitted to estimate the $90^\circ$ and $180^\circ$ pulse lengths. Deviations from the ideal response can motivate further investigation of the experimental conditions. For example, an offset in the fitted curve may be needed to describe measurements affected by NMR magnetic field inhomogeneity, off-resonance excitation, or radiation damping. Similarly, a decay envelope can account for a reduction in the oscillation amplitude at longer pulse durations due to RF field inhomogeneity or relaxation during the pulse. These effects are discussed in detail by Keifer.\cite{Keifer1999} The damping term is not necessarily required when fitting a limited range of pulse durations, particularly when the data extends only slightly beyond the $180^\circ$ pulse length.
\subsection{Longitudinal Relaxation}
Longitudinal relaxation describes the recovery of the nuclear magnetization component parallel to the applied static magnetic field toward its equilibrium value through interactions between the spins and their surrounding environment (the lattice). The characteristic recovery time, $T_1$, provides information about the local magnetic environment and molecular dynamics of a sample, making it an important parameter in applications such as material characterization. Measuring $T_1$ allows students to explore how microscopic interactions govern energy exchange between nuclear spins and their surroundings.

An inversion-recovery experiment allows students to measure $T_1$ and investigate its dependence on properties of the sample. In the two-pulse interface, a $180^\circ$ pulse is applied to invert the longitudinal magnetization, followed by a variable recovery time $t$ and a $90^\circ$ pulse to rotate the recovered longitudinal magnetization into the transverse plane for detection. The resulting FID provides a measure of the longitudinal magnetization at the end of the recovery period. The inversion recovery phase cycle described by Kingsley,\cite{Kingsley1994} which is built into the interface as a two-pulse phase cycling option, should be used to isolate the desired signal contribution. The results can be compared with those obtained using the standard four-step CYCLOPS cycle to demonstrate how phase cycling can suppress not only artifacts and offsets but also unwanted signal contributions such as spin echoes. The resulting signal can be fitted to 
\begin{equation}
S(t) = |M_z(t)| = |M_0(1-Be^{-t/T_1})|
\label{eq:t1}
\end{equation}
where $M_0$ is the equilibrium longitudinal magnetization and $B = 2$ for a homogeneous magnetic field with perfect pulses. The signal measure $S(t)$ can be obtained from any quantity proportional to $M_z(t)$, such as the initial FID amplitude, the peak magnitude of its Fourier transform, or the peak or integrated area of a Lorentzian fit to the spectrum. While ideally $B = 2$, allowing $B$ to vary may improve the fit when inversion is imperfect or the RF field is nonuniform.

\begin{figure}
\centering
\includegraphics[width = \linewidth]{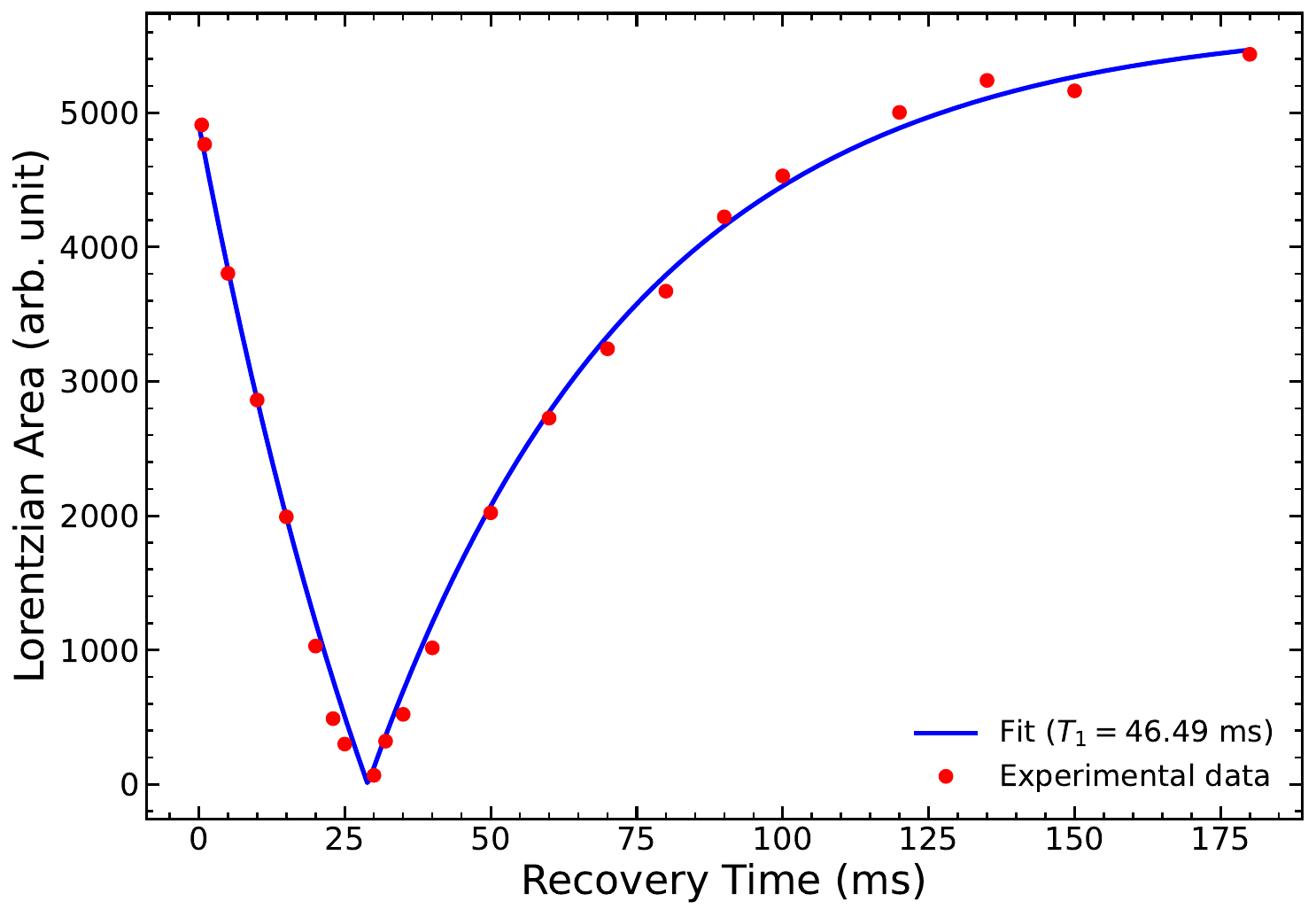}
\caption{Inversion-recovery of the longitudinal relaxation time $T_1$ using NQR in sodium chlorate ($\ce{NaClO3}$) at room temperature. The area of the Lorentzian peak fit to the magnitude spectrum of the free induction decay is plotted as a function of recovery time. The solid curve shows a fit to the inversion-recovery model in Eq.~\ref{eq:t1}, yielding $T_1 = 46.49$ ms)}
\label{fig:t1_nqr}
\end{figure}

Figure~\ref{fig:t1_nqr} shows an inversion-recovery measurement using NQR in sodium chlorate at room temperature. Fitting the Lorentzian peak area as a function of recovery time yields $T_1=46.49$ ms, in reasonable agreement with previous measurements.\cite{Weber1961,Zamar1998,Ramesh2008}

Beyond measuring $T_1$ for a single sample, the dependence of relaxation on sample composition can also be investigated. For example, NMR measurements using solutions with varying paramagnetic-ion concentrations demonstrate how these ions enhance nuclear relaxation. This provides a practical connection between spin-lattice interactions and the use of $T_1$ measurements to characterize materials.
\subsection{Transverse Relaxation and Spin Echoes}
Following an RF excitation pulse, the FID provides a measure of the transverse nuclear magnetization. The observed decay is characterized by the effective relaxation time $T_2^\star$, which accounts for both transverse relaxation and additional dephasing caused by static magnetic-field inhomogeneities. The transverse relaxation time $T_2$ characterizes the irreversible loss of phase coherence among nuclear spins due to spin–spin interactions. Because $T_2$ influences both the lifetime of transverse magnetization and the spectral linewidth, it is, like $T_1$, an important parameter in applications such as material characterization. Spin-echo techniques allow the effects of static field inhomogeneities to be refocused, making it possible to measure $T_2$ more directly.

In the two-pulse experiment, a $90^\circ$ pulse is applied, followed by a $180^\circ$ pulse after a delay $\tau$. The second pulse refocuses dephasing caused by static magnetic-field inhomogeneities, producing an echo at time $2\tau$.\cite{Hahn1950} Because the echo forms after the initial RF pulse and associated probe and amplifier transients have decayed, its signal is much cleaner than the FID. Students can vary $\tau$ and measure the resulting echo amplitude to investigate transverse relaxation. The spin-echo phase cycle described by Kingsley is recommended.\cite{Kingsley1994}

\begin{figure}
\centering
\includegraphics[width = \linewidth]{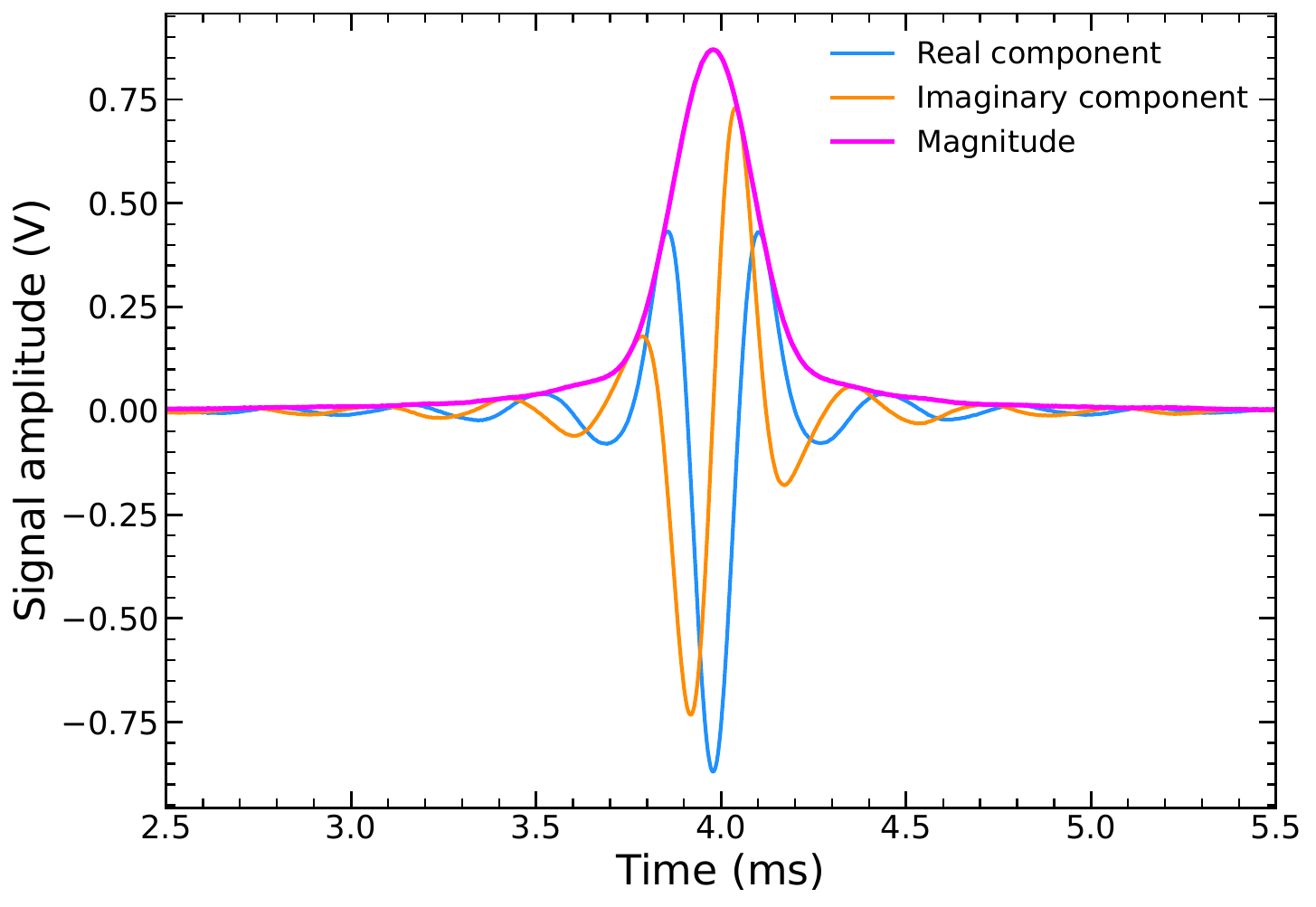}
\caption{NMR spin-echo signal measured from glycerin in a 0.7 T magnetic field, showing the real, imaginary, and magnitude components in the time domain.}
\label{fig:spinecho}
\end{figure}

Figure~\ref{fig:spinecho} shows a representative spin echo measured from glycerin in a 0.7 T magnetic field. Depending on the sample, diffusion effects may also contribute to echo attenuation, complicating the measurement of $T_2$ from a simple fit of a series of individual spin echoes. The CPMG experiment, discussed in the following subsection, provides a way to study the transverse relaxation time and diffusion effects in greater detail.
\subsection{CPMG and Diffusion}
\begin{figure}
    \centering
    \includegraphics[width=\linewidth]{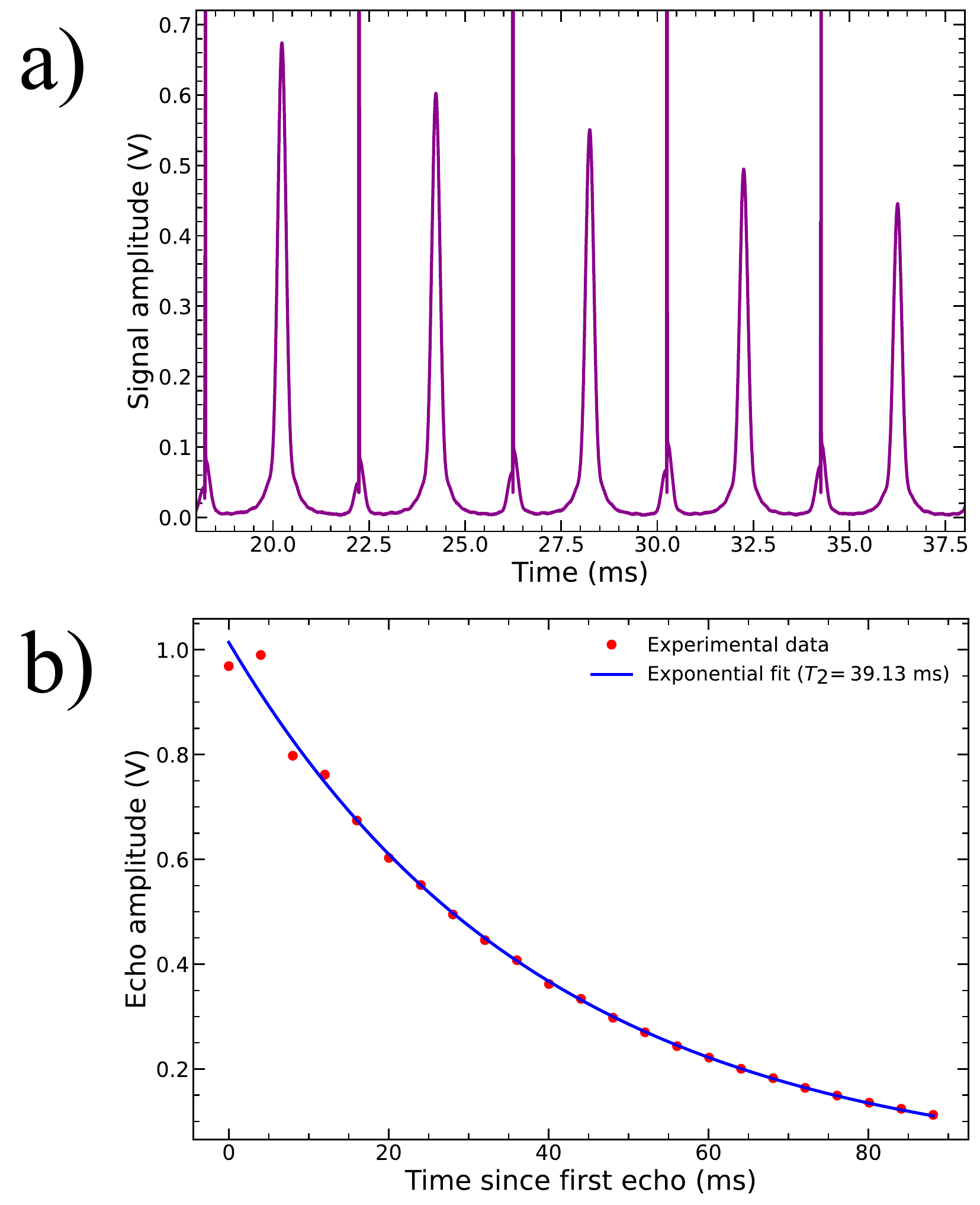}
    \caption{Carr-Purcell-Meiboom-Gill (CPMG) NMR measurements of glycerin at a magnetic field of 0.7 T. (a) Magnitude of the acquired signal over time. The successive spin echoes are visible as peaks in the signal, while the sharp spikes between echoes correspond to the applied $180^\circ$ refocusing pulses. (b) Extracted echo amplitudes over time with an exponential decay fit, yielding $T_2 = 39.13\text{ ms}$.}
    \label{fig:cpmgtrain}
\end{figure}

The CPMG interface can be used to generate a train of spin echoes by applying a series of $180^\circ$ refocusing pulses rather than just one. Figure~\ref{fig:cpmgtrain}(a) shows such an echo train, and Fig.~\ref{fig:cpmgtrain}(b) shows the extracted echo peaks. By measuring the echo amplitudes as a function of time, students can estimate $T_2$ from an exponential fit to the decay using data obtained in a single experiment. This provides an efficient alternative to measuring individual spin echoes at different inter-pulse delays. Furthermore, acquiring multiple echoes within a single CPMG sequence can reduce diffusion-related attenuation compared with measurements using individual spin echoes, as will be discussed below.

Figure~\ref{fig:cpmgtrain}(b) shows the extracted echo amplitudes as a function of time for glycerin measured at a magnetic field of $0.7$ T, along with an exponential fit to the decay. The exponential fit gives a $T_2$ of $39.13$ ms, which is consistent with the $\sim40$ ms value obtained in our lab for the same sample using a commercial bench-top NMR spectrometer (SpinCore Technologies iSpin-NMR). As can be seen in Fig.~\ref{fig:cpmgtrain}(b), the echo amplitudes may deviate from a simple exponential decay during the initial part of the train. This behavior, known as the early echo transient, can arise from the spin dynamics of the CPMG sequence in inhomogeneous static and RF magnetic fields in NMR.\cite{HurlimannGriffin2000}

In liquid samples, molecular diffusion through magnetic-field gradients can contribute to echo attenuation.\cite{CarrPurcell1954} Because diffusion-related dephasing accumulates during each inter-pulse interval, reducing the spacing between refocusing pulses can lessen this contribution and help isolate the intrinsic transverse relaxation. Comparing the conventional spin-echo amplitude with the CPMG echo amplitude at the same total evolution time allows the influence of diffusion on the measured signal to be assessed. Additional investigation can be done by varying the echo spacing and comparing echo height results. This effect is sample-dependent and is not expected to be important in every system.

Beyond the experiments described above, the spectrometer supports a range of additional experiments through its flexible pulse-sequence design and configurable parameters. Students can explore different RF pulse envelopes, compare phase-cycling schemes, and investigate how sequence timing and other experimental parameters affect the measured signal. The system also allows users to construct and test custom pulse sequences within the limits of the waveform generator, providing opportunities to explore NMR and NQR techniques beyond those covered in this paper.

\section{Conclusion and Outlook}
In this study, we have presented an accessible NMR/NQR spectrometer for undergraduate physics instruction. The spectrometer is capable of many classic magnetic resonance experiments, such as the measurement of the free induction decay, pulse calibration, spin echoes, and CPMG sequences. Beyond these experiments, its modular circuit design and arbitrary waveform generation capabilities make it well-suited for providing students with access to the signal chain electronics and allowing students to explore custom pulse sequences, RF pulse envelopes, phase-cycling schemes, and signal phasing. By providing direct access to the underlying electronics and pulse-sequence design, the spectrometer offers a hands-on alternative to the traditional black-box approach to NMR/NQR instrumentation. This setup has been integrated successfully into an advanced undergraduate laboratory course, and an outline of representative experiments is provided for instructional use. The spectrometer's capabilities are demonstrated through NQR measurements of $\ce{NaClO3}$ and NMR measurements of glycerin.

The spectrometer operates at frequencies below 30 MHz and is therefore intended for low-frequency magnetic resonance experiments. A possible future extension would be the introduction of a magnetic-field gradient, allowing spatially dependent measurements and providing an opportunity to introduce fundamental concepts underlying magnetic resonance imaging (MRI). This would broaden the range of instructional experiments while building on the spectrometer's existing modular architecture.

%
%

%

\begin{acknowledgments}
We acknowledge the Department of Physics at the University of Illinois at Urbana-Champaign for sponsoring the research conducted in this paper. D.R. acknowledges the support of the Ralph O. Simmons Undergraduate Research Scholarship.
\end{acknowledgments}

\section*{Author Contributions}
E.V.C and R.W.G conceived of the research project idea, supervised the project, acquired funding, and edited/reviewed the manuscript. R.W.G built the in-house low-noise amplifiers as well as the NMR and NQR probe, prepared the samples for data curation, contributed to the development of the instructional experiments, and wrote the descriptions of the NMR and NQR experimental samples and probe configurations. S.C. assisted with manuscript preparation and contributed to the testing and troubleshooting of the experimental setup. D.R. wrote all drafts of the manuscript, developed all the instrumentation protocols and graphical interface in Keysight Visual Engineering Environment (VEE), performed unit testing of all software and hardware programs, and performed data curation and analysis.
\bibliography{references}

\end{document}


\begin{center}
    {\Large \textbf{Supplementary Material}}\\
    {\large A True Arbitrary Waveform Programmable Pulsed NMR and NQR Setup for Undergraduate Instruction}
\end{center}
\clearpage
\section{Component Costs and Equipment Substitution}
Table~\ref{tab:components_price} lists the components used in the spectrometer, their supplier, and associated estimated cost. For discontinued models, a secondary supplier is listed for reference. However, prices may vary between secondary suppliers.
\begin{table*}[ht]
\centering
\caption{Components used in the NMR/NQR spectrometer and their
approximate costs.}
\label{tab:components_price}
\begin{tabularx}{\textwidth}{l l l X}
\hline\hline
Component & Model & Estimated cost (USD) & Supplier \\
\hline
Master waveform generator & Keysight 33521B & \$3,450 & Keysight \\
Mixing waveform generator & Keysight 33520B & \$4,500 & Keysight \\
RF power amplifier & ENI 320L (legacy model) & \$1,850 & Aumictech or other resellers  \\
Data acquisition (DAQ) device & Keysight U2353A & \$1,900 & Aumictech or other resellers \\
DAQ terminal block and cable & Keysight U2901A & \$150 & Aumictech or other resellers \\
RF double-balanced mixers (2) & Mini-Circuits ZAD-1+ & \$68.22 each & Mini-Circuits \\
RF power splitter & Mini-Circuits ZSC-2-1W+ & \$65.71 & Mini-Circuits \\
RF preamplifier & Miteq AU-1046  & \$150 & eBay \\
Low-noise instrumentation amplifiers (2) & AD624 & \$18 each & eBay \\
Standard laboratory components\footnote{Includes crossed diodes, low-pass filter components, resistors, capacitors, connectors, wiring, and other standard electronic components.}
& -- & Approx. \$100 & Electronic-component suppliers \\
\hline\hline
\end{tabularx}
\end{table*}

The spectrometer also incorporates a custom-built NMR/NQR probe and a quarter-wave coaxial cable connecting the probe to the receiver circuitry. The probe can be constructed in-house or obtained commercially from manufacturers offering compatible probes at a variety of different prices.

The total cost of reproducing the spectrometer can be reduced considerably by substituting some of the listed equipment with less expensive or modern alternatives, or by using instruments already available in a teaching laboratory. Several components in the present configuration are older models and are included to document the specific apparatus used in this work, rather than as essential requirements of the design. The waveform generators and RF power amplifier are expected to remain the most substantial costs.

Particular care should be taken when replacing the waveform generators or DAQ, as the control software is specifically configured for the instruments used in this work. Replacing the DAQ with another model should be relatively straightforward, although the software will need to be updated wherever the DAQ is configured or accessed. Replacing the waveform generators is potentially more involved, as the spectrometer relies on their specific capabilities for RF waveform generation, pulse sequencing, trigger-based timing, clock synchronization, and phase-coherent operation. Alternative generators must therefore be carefully evaluated to ensure that these capabilities are preserved and that they can be integrated into the existing control software.
\section{Keysight VEE Program}
The Keysight VEE program developed for the use of our NMR/NQR setup is available in the accompanying GitHub repository: https://github.com/RatchevD/Arbitrary-NMR-NQR-Spectrometer. The repository will be maintained to provide access to updated versions of the software.
\section{Additional Setup Details}
\subsection{Instrument Connections and Configuration}
Communication between the computer and the spectrometer instruments is managed through Keysight VEE Pro using the Keysight IO Libraries Suite. The IO Libraries Suite provides the necessary instrument communication libraries (VISA) and utilities. The included Keysight Connection Expert utility can be used to identify connected instruments, verify communication, and determine their VISA addresses.

Both waveform generators communicate with the computer through GPIB, while the Keysight U2353A data acquisition (DAQ) device connects through USB. Once the instruments are connected and detected by Connection Expert, their VISA addresses must be entered in the VEE Instrument Manager. These addresses should be checked and updated whenever an instrument is connected through a different GPIB address or USB configuration. The appropriate U2300A-series DAQ driver must also be installed for communication with the U2353A through VEE.

The VISA address assigned to each instrument in the VEE Instrument Manager must also match the address specified in the corresponding instrument I/O objects within the VEE program. These objects handle communication with the instruments through SCPI commands. If the addresses do not match, the program will be unable to establish communication with the corresponding instrument and will return an error during execution.

The two waveform generators are synchronized using a 10 MHz reference clock. A BNC cable connects the 10 MHz output of the mixing waveform generator (Keysight 33520B) to the external reference clock input of the master waveform generator (Keysight 33521B)
\subsection{DAQ Wiring and Configuration}
The Keysight U2353A DAQ connects to the U2901A terminal block through the supplied 68-pin SCSI-II cable. The terminal block provides accessible screw terminals for connecting the receiver outputs and external trigger signals. The DAQ is separately connected to the computer using a USB cable.

The two filtered outputs from the receiver's in-phase and quadrature detection channels are connected to the first two analog input channels of the DAQ, AI101 (pin 1) and AI102 (pin 2), respectively. The in-phase channel uses AI\_GND (pin 39) as its signal return, while the quadrature channel uses AO\_GND (pin 11). These ground terminals are internally connected on the U2353A, along with D\_GND, and therefore share a common ground reference. The external acquisition trigger from the master waveform generator is connected to EXTD\_AI\_TRIG (pin 45), with its ground reference connected to D\_GND (pin 62).

Within the Keysight VEE Instrument Manager, the byte-order setting in the U2353A's advanced instrument properties must be set to least significant byte first (LSB).
\section{Timing and Synchronization}\label{supp:timing}

Precise timing and synchronization are critical to NMR/NQR experiments, where the relative timing of RF pulses, mixing waveforms, and signal acquisition directly determines the evolution and measurement of the spin system. As a result, particular care was taken to minimize timing errors throughout the experimental sequence. This was achieved by exploiting the arbitrary waveform sequencing capabilities of the Master AWG to coordinate the timing of the various experimental operations, as described in Section~\ref{supp:pulsegen}.

A timing diagram for a single system scan is shown in Fig.~1 of the main text. At the start of each scan, the control computer sends an SCPI command to configure the DAQ unit for digitization upon receiving an external trigger. To ensure the DAQ unit is ready, the computer pauses for a scheduled delay of approximately $10$ ms before triggering the master AWG, which then dictates the timing for the rest of the system. The master AWG operates on a $10$ MHz reference clock, which is synchronized with the mixing waveform generator via a BNC cable connecting their respective reference ports.

Upon receiving a trigger from the computer, the master AWG outputs a zero-amplitude waveform for the duration of a user-specified de-blanking delay, followed by the programmed RF pulse sequence and a subsequent zero-amplitude waveform corresponding to the specified transient delay. The de-blanking delay allows the RF amplifier to reach its operating state before the application of the RF pulse sequence, while the transient delay lets residual transients decay before the DAQ unit begins to acquire data. The arbitrary waveform is generated at a sampling rate of up to 250 MSa/s, corresponding to a $4$ ns spacing between samples. 

This output is accompanied by a TTL sync pulse that follows the same timing structure, remaining low at the beginning of the scan, transitioning high at the start of the deblanking delay, and returning low at the end of the transient delay. The rising edge of the sync pulse triggers the mixing waveform generator and can also be used to trigger gated RF amplifiers, although the ENI 320L amplifier used in this work does not use gating. The falling edge of the sync pulse triggers the DAQ unit to begin digitizing the signal for a user-specified number of points. The sync rising edge can additionally be used to initiate data acquisition for sequences in which data acquisition needs to happen alongside the RF pulse sequence, such as in a Carr-Purcell-Meiboom-Gill (CPMG) sequence.

Following the transient delay, the control computer waits for the user-specified repetition delay, which sets the time between successive scans and allows the spin system to return toward its initial state. Because this delay is controlled by the computer and is therefore subject to operating-system timing uncertainty, the sequence outputted by the master AWG contains a precise zero-amplitude waveform of the same duration following the transient delay. Only after this interval does the AWG enter a waiting state for the next computer trigger. Any trigger received before the repetition delay has elapsed is therefore ignored, and the affected scan is repeated upon the subsequent trigger. This approach ensures that each scan begins only after the full repetition delay has elapsed, all instruments maintain synchronization from the start to end of each scan, the transmitted RF signal remains phase-locked between scans, and precise AWG-controlled timing is used for the time-critical portions of the spectroscopic operation.

\section{Pulse Sequence Generation}\label{supp:pulsegen}
The NMR/NQR spectrometer relies on the Keysight 33521B's arbitrary waveform sequencing capabilities to generate its output sequences, ensure precise pulse timing, and guarantee synchronization of the remaining instruments. Individual arbitrary waveform segments can be combined into sequences, where each segment can be repeated a certain number of times, repeat until a trigger event occurs, or stop and wait for a trigger before proceeding. Additionally, each segment can modify the sync output.\cite{KeysightTrueform2026} This functionality allows for the use of the master AWG as the spectrometer's timing unit as detailed in Section~\ref{supp:timing}.

The arbitrary waveform sequence generated for any user-specified pulse sequence consists of two main components: pulse segments and delay segments. For a pulse segment, the relevant parameters inputted by the user are the pulse frequency, amplitude, length, phase, and sampling rate. Based on these inputs, the segment sent to the Master is simply a discretized list of amplitude points representing the sinusoidal waveform with a spacing given by the sampling rate.

Delay segments are treated differently. For extended delay periods, such as the de-blanking delay, programming every data point individually becomes memory-prohibitive. To minimize the memory usage of the AWG, each delay is split into two segments. First, an 8 $\mu $s segment is repeated for the truncated number of times it fits into the delay. Then, a smaller segment contains the precise number of remaining zero points to match the target delay length within the resolution of the sampling rate.

The sample points defining each segment are generated in the VEE software, and each segment is individually loaded into the master AWG's memory. The software then instructs the master AWG to arrange the segments in the correct sequence. The command sent to the AWG specifies the repetition count for each segment and the sync pulse behavior across the segments as discussed in Section~\ref{supp:timing}.

\section{UI Images} The following images show screenshots of the graphical user interface developed in Keysight VEE.
\begin{figure}[hbt!]
    \centering
    \includegraphics[width=1\linewidth]{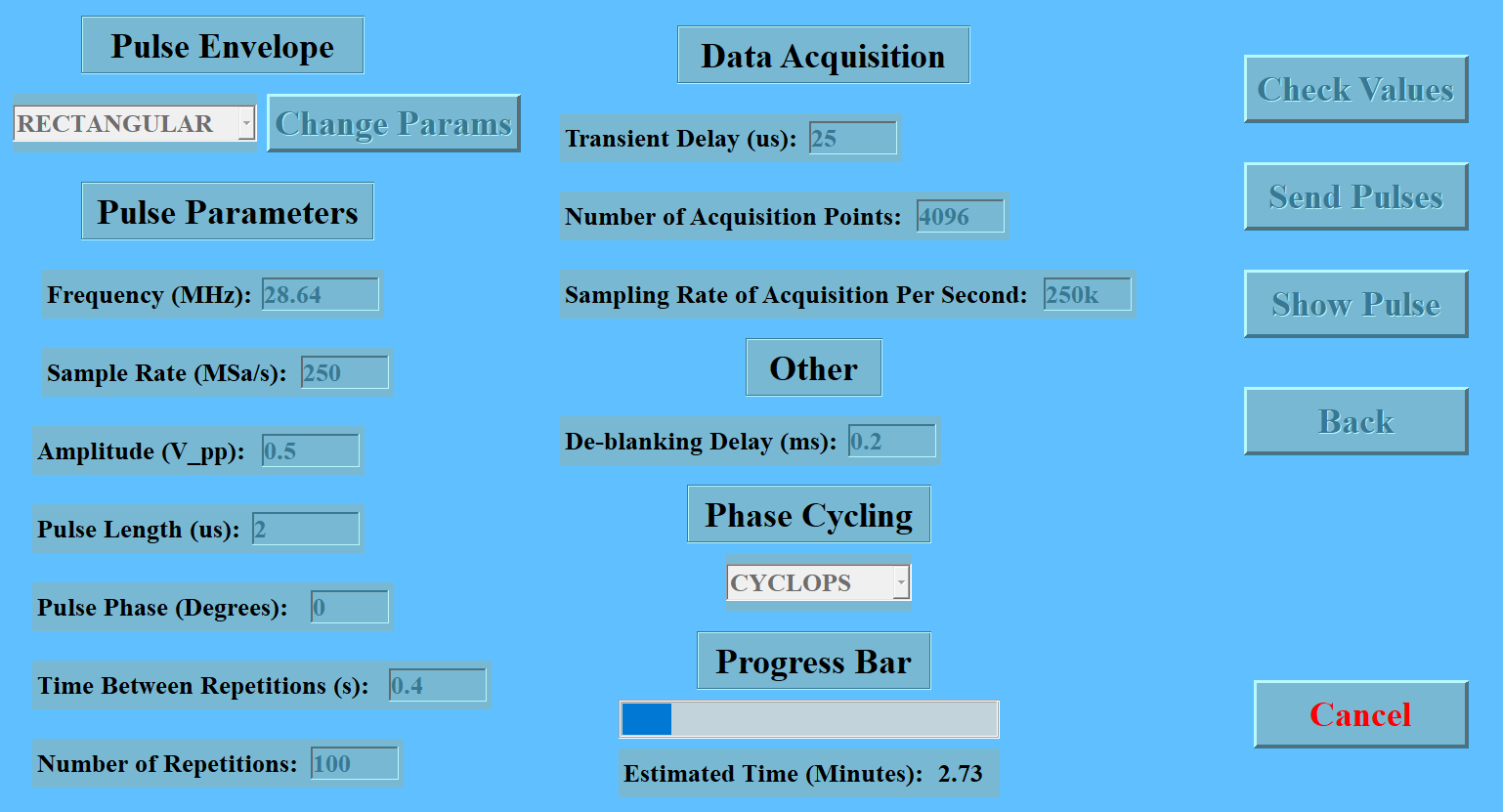}
    \caption{Software interface for the single-pulse experiment. The shown interface allows users to configure RF pulse parameters, acquisition settings, and phase cycling.}
    \label{fig:uisingle}
\end{figure}
\begin{figure}[hbt!]
    \centering
    \includegraphics[width=1\linewidth]{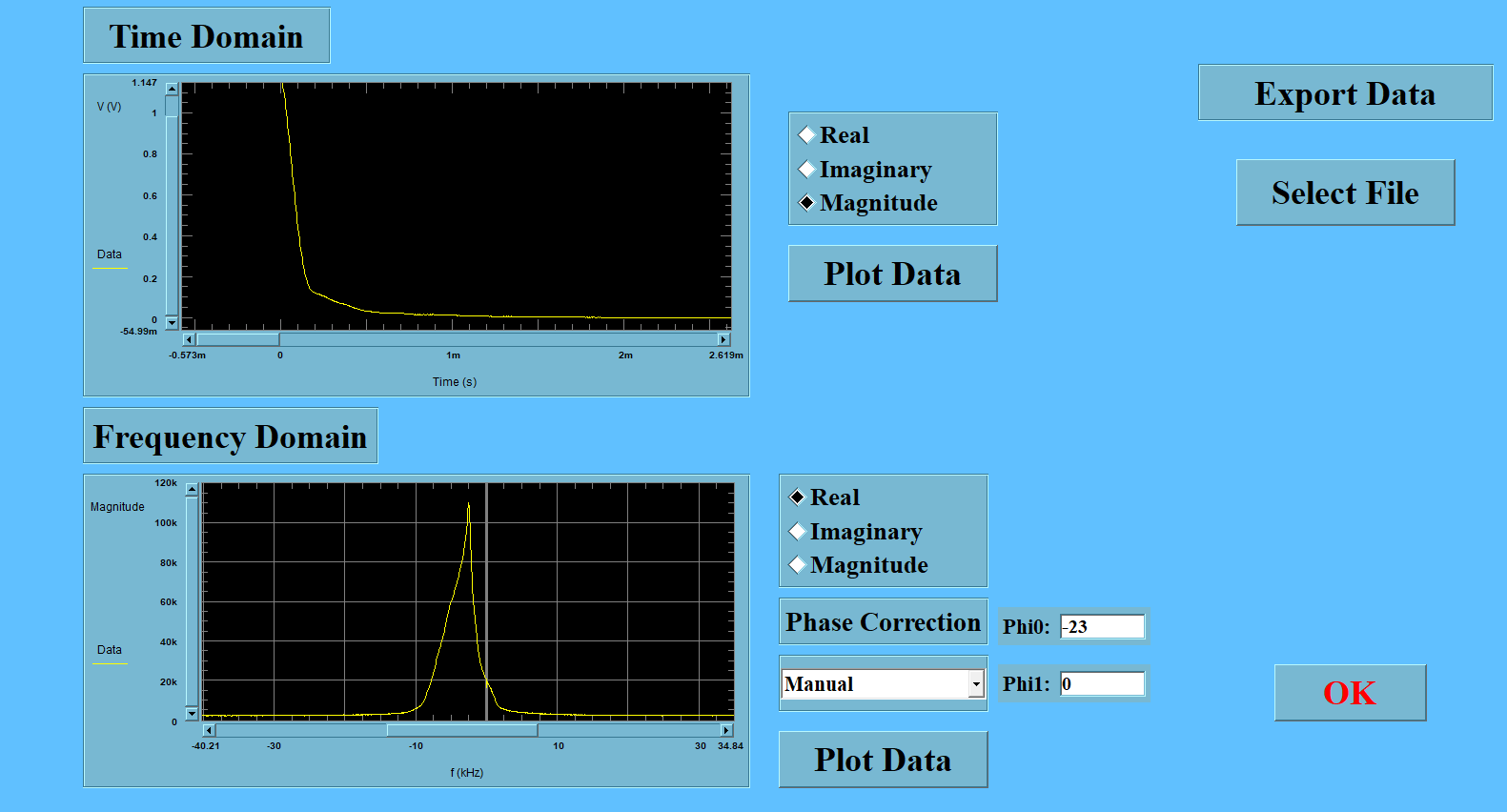}
    \caption{Data analysis interface displayed after acquisition for the single-pulse experiment. The shown interface allows students to inspect the measured signal in the time and frequency domains, view the real, imaginary, and magnitude components of the spectrum, adjust the phase of the spectrum, and export the acquired data.}
    \label{fig:uisingledata}
\end{figure}
\begin{figure}[hbt!]
    \centering
    \includegraphics[width= 1\linewidth]{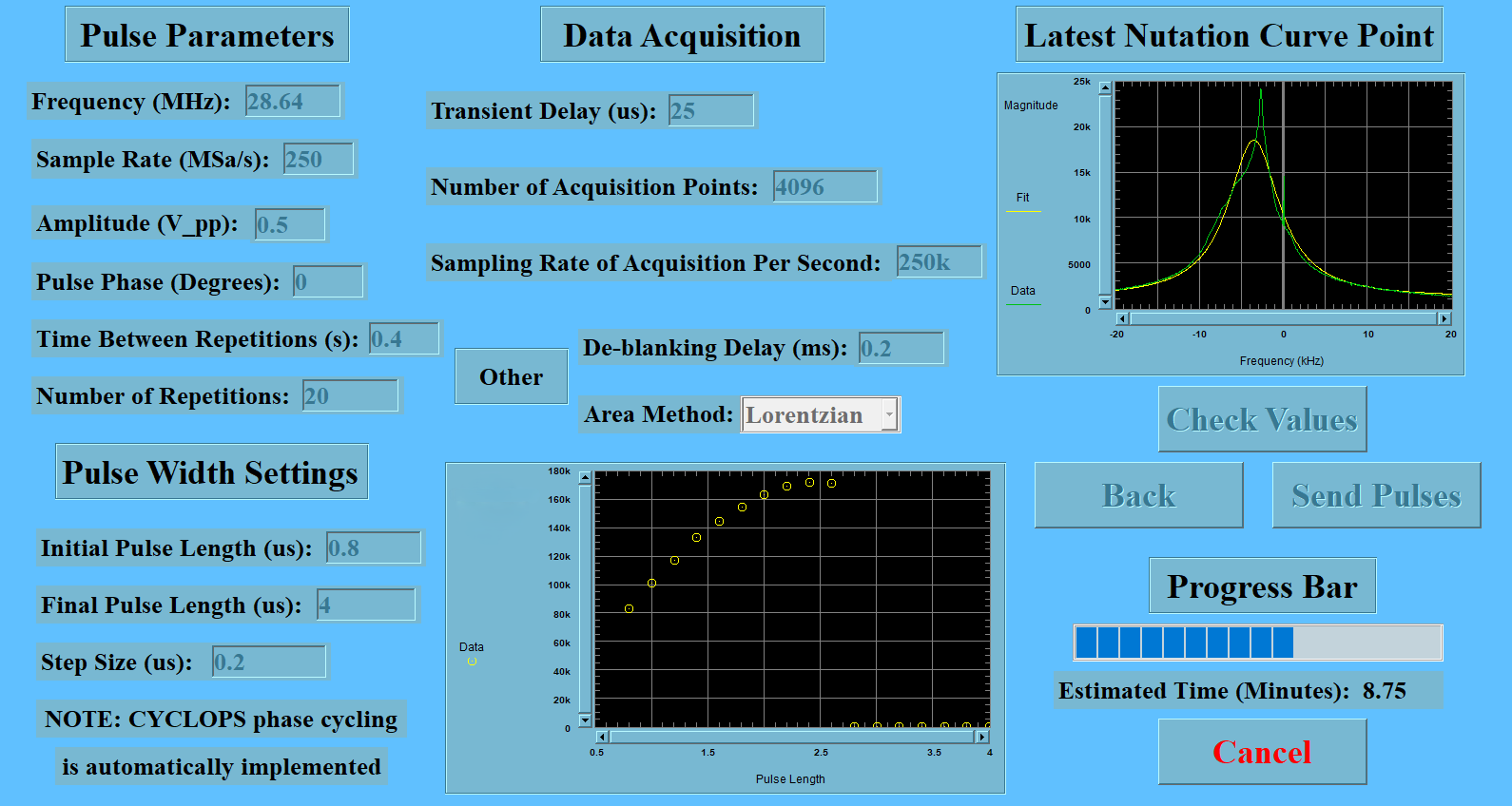}
    \caption{Software interface for automated nutation-curve measurements. The nutation curve is updated in real time as data is acquired, with the most recently acquired point and the corresponding Lorentzian fit of its spectrum displayed in the interface.}
    \label{fig:uinutation}
\end{figure}
\begin{figure}[hbt!]
    \centering
    \includegraphics[width=1\linewidth]{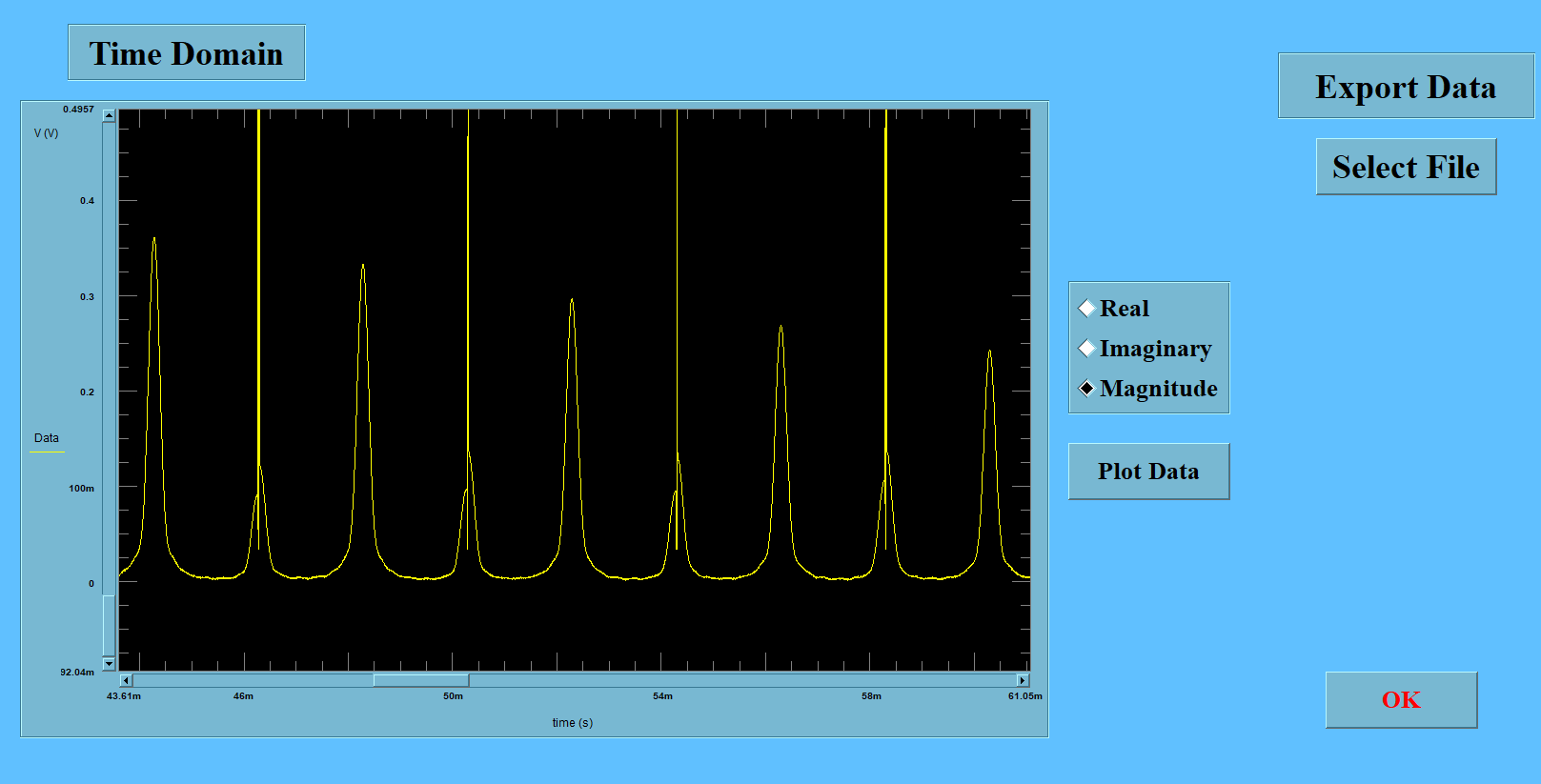}
    \caption{Software interface displaying the magnitude of an acquired Carr-Purcell-Meiboom-Gill (CPMG) signal as a function of time. The successive spin echoes are visible as peaks in the signal, while the sharp spikes between echoes correspond to the applied $180^\circ$ refocusing pulses.}
    \label{fig:uicpmg}
\end{figure}
\clearpage
\bibliography{references}